\documentclass[10pt,twocolumn,letterpaper]{article}
\usepackage[pagenumbers]{cvpr}
\usepackage[T1]{fontenc}
\usepackage{amsthm,wrapfig,placeins,microtype}
\usepackage{newtxmath}
\definecolor{cvprblue}{rgb}{0.08,0.26,0.42}
\usepackage[breaklinks,colorlinks,allcolors=cvprblue]{hyperref}
\usepackage{bookmark,xurl,flushend}
\DeclareUnicodeCharacter{FF0C}{,}
\providecommand{\Description}[1]{}
\AddToHook{env/align/begin}{\small}
\AddToHook{env/equation/begin}{\small}
\allowdisplaybreaks[1]

\newcommand{\papertitle}{Watertightization of Defective Mesh via Single-Cross Consistency}
\hypersetup{
  pdftitle={\papertitle},
  pdfauthor={Ruicheng Xiong, Tong Wang, Xiwen Sun, Qing Fang, Ligang Liu},
  pdfkeywords={watertight mesh construction, single-cross consistency,
    inside-outside classification, cell labeling, mesh repair}
}
\newtheorem{theorem}{Theorem}[section]
\newtheorem{lemma}[theorem]{Lemma}

\title{\papertitle}
\author{Ruicheng Xiong\textsuperscript{*}\quad Tong Wang\textsuperscript{*}\quad
  Xiwen Sun\quad Qing Fang\quad Ligang Liu\\[3pt]
  {\normalsize University of Science and Technology of China, Hefei, Anhui, China}\\[3pt]
  {\small\ttfamily
    \href{mailto:xiongruicheng@mail.ustc.edu.cn}{xiongruicheng@mail.ustc.edu.cn}\quad
    \href{mailto:jnwangtong@mail.ustc.edu.cn}{jnwangtong@mail.ustc.edu.cn}}\\
  {\small\ttfamily
    \href{mailto:ljyzsxw123456@mail.ustc.edu.cn}{ljyzsxw123456@mail.ustc.edu.cn}\quad
    \href{mailto:fq1208@mail.ustc.edu.cn}{fq1208@mail.ustc.edu.cn}\quad
    \href{mailto:lgliu@ustc.edu.cn}{lgliu@ustc.edu.cn}}\\[2pt]
  {\small\textsuperscript{*}Both authors contributed equally to this research.}}
\date{}

\makeatletter
\patchcmd{\@maketitle}{\vskip .375in}{\vskip 0pt}{}{}
\patchcmd{\@maketitle}{\vspace*{24pt}}{\vspace*{10pt}}{}{}
\patchcmd{\@maketitle}{\vspace*{12pt}}{\vspace*{0pt}}{}{}
\patchcmd{\abstract}{\vspace*{12pt}}{\vspace*{7pt}}{}{}

\apptocmd{\@maketitle}{\vspace{-10pt}%
\noindent\begin{minipage}{\textwidth}
  \captionsetup{type=figure}
  \centering
  \includegraphics[width=0.74\linewidth]{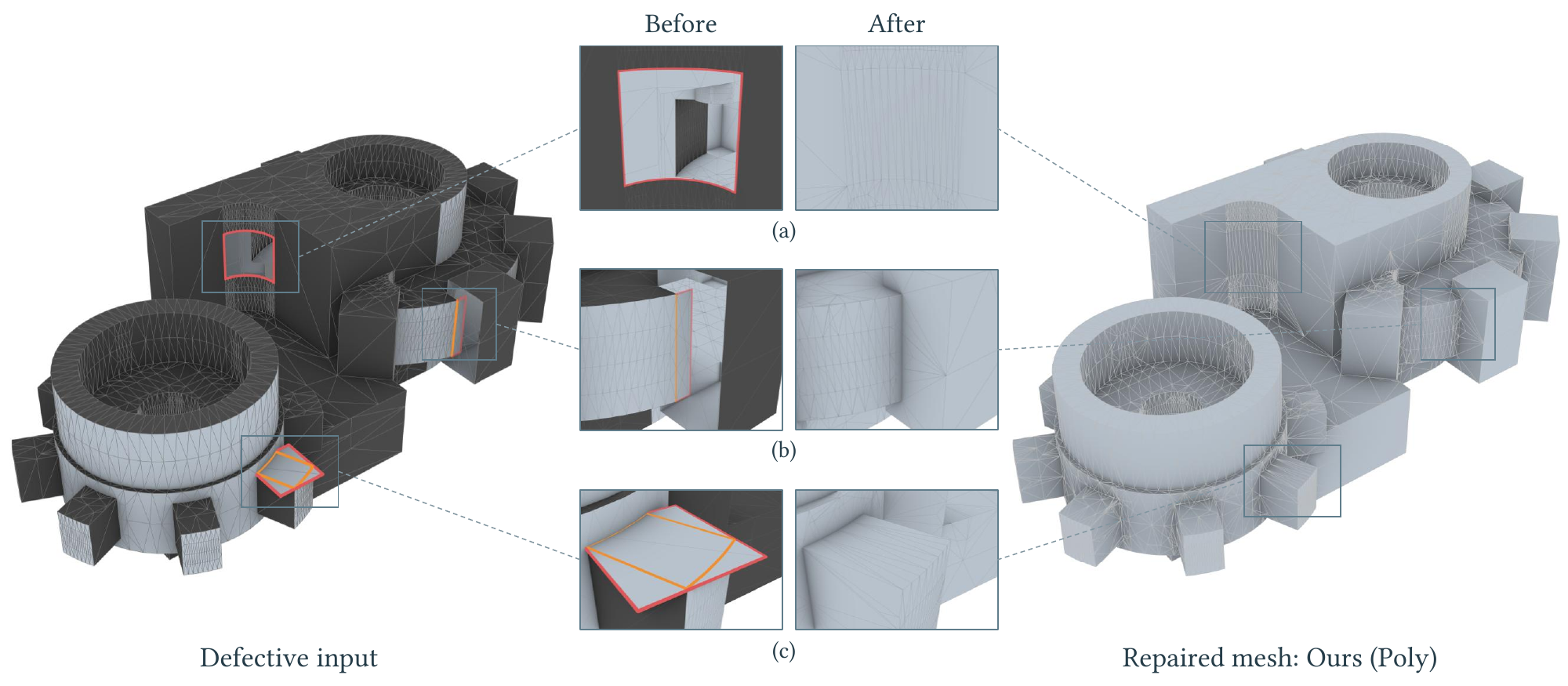}
  \caption{Defective input and watertight reconstruction using Ours (Poly). Left: the input mesh, with open boundaries marked by red curves, self-intersection curves in orange, and back-facing faces in black. Middle: three paired close-ups (a)--(c), with the input on the left and corresponding repaired regions on the right. Right: the repaired mesh after classifying the VolumeMesher polyhedral embedding and postprocessing the extracted boundary.}
  \label{fig:teaser}
\end{minipage}\par\vspace{9pt}
}{}{\PackageError{preprint}{Unable to place the opening illustration}{}}
\makeatother

\begin{document}
\maketitle
{\small\setlength{\baselineskip}{10.3pt}\begin{abstract}
Constructing watertight meshes from defective inputs is challenging when holes, gaps, self-intersections, and inconsistent face orientations obscure the solid boundary.  We present an orientation-independent method that infers a solid by optimizing inside–outside cell labels on a volumetric embedding. Our key insight is single-cross consistency: a local projection segment between opposite-side offsets of a well-formed solid boundary crosses it exactly once. This property provides a geometric criterion for evaluating candidate solid interpretations. Each labeling induces inner and outer zero offsets represented by half-faces， and we formulate an area-weighted Defect Evidence Energy that penalizes zero or multiple intersections and test segments that are long relative to the local face scale. We minimize this energy through iterative graph cuts with frozen defect-evidence coefficients, followed by group-based refinement. We further introduce a local refinement procedure based on conforming subdivisions and cell relabeling, with a guarantee of a closed, embedded manifold boundary under valid embedding and subdivision assumptions. Experiments on controlled defective inputs demonstrate that our classifier maintains high classification accuracy under increasing orientation inconsistencies. Watertightization experiments on autoregressively generated meshes confirm that the generated outputs are watertight, manifold, and free of self-intersections.
\end{abstract}
\par}
\smallskip
{\small\noindent\textbf{Keywords}\quad watertight mesh construction, single-cross consistency, inside--outside classification, cell labeling, mesh repair\par}

\section{Introduction}\label{sec:intro}

Watertightness is a key requirement for meshes used in physical simulation, additive manufacturing, and solid Boolean operations. Yet meshes created for visualization or shared online can appear valid despite holes, gaps, self-intersections, non-manifold elements, and inconsistent orientations~\cite{zheng2023visual}. Such defects can arise from computer-aided design (CAD) modeling and data exchange~\cite{wassermann2019integrating}, incomplete scanning~\cite{Pernot2006} and mesh simplification~\cite{Gumhold2003}. Autoregressive generators such generate explicit meshes from token sequences~\cite{Chen2024MeshAnythingV2,Weng2025BPT}, but do not guarantee watertightness or consistent face orientations. Such defects can prevent a surface from defining an unambiguous interior, limiting its use in solid-based applications.

Existing methods for watertight mesh construction broadly fall into two categories: local surface-based repair and global volumetric reconstruction. Surface-based repair directly modifies the input through operations such as boundary-based hole filling~\cite{Liepa2003} and cutting and stitching along self-intersections~\cite{Attene2014}. These operations can preserve unaffected geometry, but their combination becomes difficult when defects overlap: hole filling requires suitable boundary loops, while intersection resolution alone does not infer missing geometry. Representative volumetric methods instead embed the input surface in a volumetric cell complex, classify its cells as inside or outside, and extract the interface between differently labeled cells to construct a watertight mesh. Several algorithms provide practical means of constructing such embeddings, including fTetWild~\cite{hu2020fast}, VolumeMesher~\cite{DiazziAttene2021}, and robust constrained Delaunay tetrahedrization for valid piecewise-linear complexes~\cite{Diazzi2023CDT}. However, widely used cell classification strategies still depend on input or recovered face orientations. The winding-number filtering in fTetWild uses generalized winding numbers~\cite{Barill2018}, which accumulate signed solid angles contributed by the input triangles. Inconsistent orientations can distort this aggregate and substantially alter the reconstructed solid. VolumeMesher uses orientation-derived graph-cut costs, while Visual-Preserving Mesh Repair~\cite{zheng2023visual} estimates patch orientations from visibility before applying a similar graph-cut formulation. These visual estimates do not by themselves guarantee that the orientations agree with a consistent solid interpretation. The underlying difficulty is that outward orientation and inside--outside classification are coupled: orienting a patch outward already entails deciding which side belongs to the solid. This suggests that, instead of first recovering face orientations and then classifying the solid, we should treat the inside--outside labeling itself as the primary unknown and validate it directly. We therefore seek a criterion that evaluates a candidate labeling without requiring either input or recovered face orientations.

\begin{figure}[t]
    \centering
    \includegraphics[width=\linewidth]{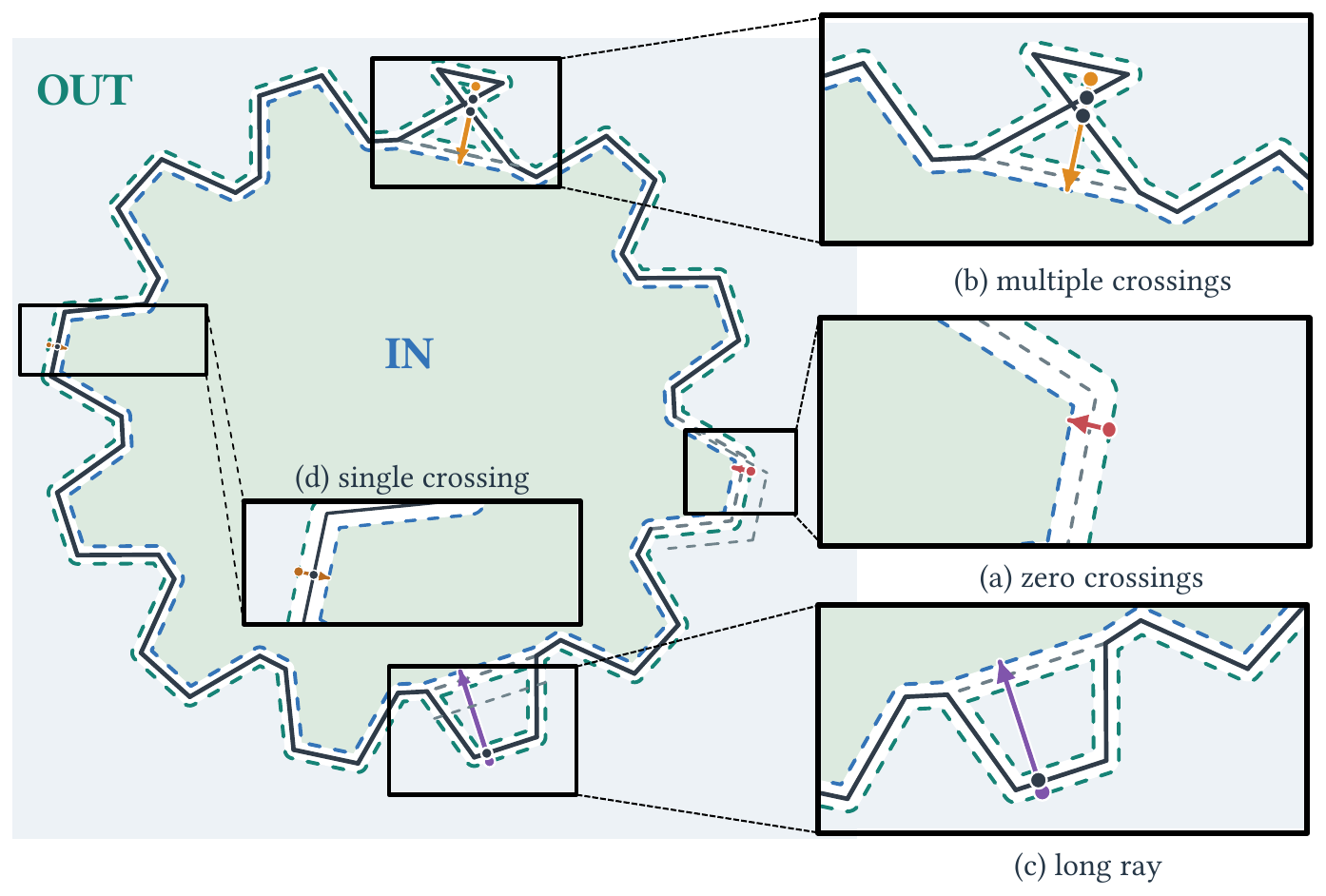}
    \caption{Single-cross consistency and its violations. (a) Zero intersections and (b) multiple intersections indicate a hole or geometric ambiguity. (c) When both sides of a local input patch receive the same label, the opposite-labeled target lies elsewhere and produces a nonlocal segment. (d) Under a consistent inside--outside labeling, a test segment between opposite offset patches crosses a well-formed solid boundary once. }
    \label{fig:single_cross_insight}
\end{figure}

We derive such a criterion from \emph{single-cross consistency}, a local property of a well-formed solid boundary that can be tested directly on a candidate inside--outside labeling. Given a candidate labeling, around each boundary point, there are two infinitesimal offsets: one labeled outer and one labeled inner. If the labeling is consistent with a valid solid, a short segment connecting a point on one offset to its closest-point projection on the opposite offset crosses the boundary exactly once. Crucially, this test depends only on the proposed inner/outer labels and the resulting intersections with the input geometry, not on input or recovered face orientations. This observation suggests a way to assess a candidate interpretation of a defective surface: construct corresponding inner and outer offsets from the candidate labeling and examine how the segments between them intersect the input. Zero intersections indicate a missing barrier, while multiple intersections indicate geometric ambiguities such as overlapping and self-intersection. When a candidate labeling assigns the same label to both sides of an input patch, the two offset patches cannot form test segments with each other. Their segments must instead reach outside the region between these offsets, potentially becoming long even when they intersect the input only once. We therefore use both intersection counts and segment lengths to evaluate candidate labelings without relying on input face orientations.

To turn this observation into a classification method, we embed the input mesh in a volumetric cell complex, and assign each cell an \texttt{IN} or \texttt{OUT} label. The labels define a discrete solid boundary as the interface between inside and outside. We construct test segments on input faces and non-input interface faces, and use the intersection counts and lengths of test segments into an \emph{Defect Evidence Energy}. The energy penalizes zero or multiple input intersections, as well as single-intersection segments that are long relative to the local face scale. We evaluate it using a zero-offset half-face representation on the cell complex, avoiding the explicit construction of offset surfaces.

Because changing the labels also changes the offset correspondences, the resulting energy is nonconvex. At each iteration, we fix the current penalty coefficients associated with the half-faces to construct a binary labeling subproblem, which can be solved optimally by a standard min-cut. We then update the offset correspondences and recompute the full energy to evaluate the proposed labeling. We alternate these graph-cut proposals with group-based refinement, accepting only updates that decrease the full energy. The overall procedure provides an approximate solution without a global-optimality guarantee.

We implement the same classifier on tetrahedral embeddings generated by fTetWild~\cite{hu2020fast} and polyhedral embeddings generated by VolumeMesher~\cite{DiazziAttene2021}. To construct a watertight mesh, we extract the inside--outside interface and remove its non-manifold configurations through local refinement, where we perform conforming stellar subdivisions of selected inside simplices and relabel the resulting cells. Under valid, nondegenerate embedding and subdivision assumptions, this procedure produces a closed, embedded manifold interface without self-intersections. Experiments on controlled defective inputs show that our method maintains high classification accuracy, outperforming exsiting methods. We also evaluate our method on meshes generated by autoregressive mesh generators, and results show that our method produces outputs with no open boundaries, non-manifold elements, or self-intersections, while maintaining a good geometric fidelity. 

Our main contributions are:
\begin{itemize}[leftmargin=2em]
    \item Single-cross consistency, an orientation-independent criterion for evaluating candidate solid interpretations through intersection multiplicity between input and test segments.
    \item An area-weighted Defect Evidence Energy with a zero-offset half-face representation, optimized through graph-cut proposals and group-based refinement.
    \item A local non-manifold refinement method based on conforming stellar subdivisions and cell relabeling.
\end{itemize}
\section{Related Work}
\subsection{Direct Repair of CAD Models}
Directly repairing CAD models involves identifying the types of model defects and fixing them on a case-by-case basis. \citet{petersson2001detecting}
use multi-level strategies to detect self-intersections of trimming curves and interactively repair gaps using transfinite interpolation.
\citet{yang2005method} introduce a procedural verification method for CAD models in STEP and IGES formats by
extracting topological information and checking geometric and topological errors hierarchically. \citet{yang2006repairing} propose a repair method based on the design history.
They use an expert system to analyze dependencies and patterns in feature commands and reconstruct an error-free design history tree, thereby repairing geometric errors while preserving parameters.

\subsection{CAD Mesh Generation}
Another line of research focuses on repairing CAD models by first generating surface triangulations, followed by mesh repair techniques to address defects in the generated meshes.
There are three main categories of surface triangulation methods: direct approaches, parametric approaches, and hybrid approaches.
Direct approaches operate directly on the 3D surface geometry and include Delaunay-based triangulation methods~\cite{levy2010p,levy2013variational}, 
advancing-front techniques~\cite{nakahashi1995direct,lan1996finite,tristano1998advancing}, and octree-based methods~\cite{yerry1984automatic,shostko1999surface}. 
While effective in many cases, 
these methods may suffer from robustness issues when handling complex geometries, such as boundary recovery failures~\cite{liu2014boundary} or front collisions~\cite{shewchuk1997delaunay}.

Parametric approaches perform 2D meshing in the parametric space of CAD surfaces, and then map the generated mesh back to the 3D surface~\cite{Sheng1992,Cuilliere1998,Borouchaki2000}.
Mesh quilting reduces dependence on non-uniform rational B-spline (NURBS) patch layouts by stitching the corresponding meshes~\cite{Borouchaki2000,George2017}.
Virtual topology techniques in commercial software simplify geometric topology through merging and splitting operations~\cite{Foucauld2008,Tierney2017}.

Hybrid approaches combine information from both the parametric and geometric domains to leverage the advantages of the above methods. 
Representative examples include adaptive surface meshing based on approximate boundary representations~\cite{Bechet2002}, 
remeshing-based strategies such as EQSM~\cite{Wang2006}, and unified surface remeshing frameworks with well-defined boundary 
conditions~\cite{Marchandise2011,Marchandise2014}. Recent methods integrate advancing-front strategies with parametric techniques and 
anisotropic meshing to improve mesh quality on complex CAD surfaces~\cite{Aubry2014,Aubry2015}. For NURBS models, Delaunay-based 
meshing approaches address trimming defects during the construction of valid 3D meshes~\cite{busaryev2009repairing,DeyLevine2009,Shen2016}.

\subsection{Mesh Repair}
Meshes derived from CAD models frequently contain topological and geometric defects. Mesh repair focuses on transforming such imperfect polygonal meshes into 
watertight, manifold, and high-quality representations suitable for simulation and manufacturing applications~\cite{Ju2009,Attene2013}.

Local mesh repair methods aim to detect and correct defects within localized regions while preserving the original geometry. 
Typical techniques include resolving self-intersections using adaptive voxelization and dual contouring~\cite{Ju2002,Bischoff2005}, 
explicit intersection cutting followed by local stitching~\cite{Attene2014}, and gap or hole filling using surface alignment, 
distance field optimization, or Poisson-based reconstruction~\cite{TurkLevoy1994,hornung2006robust,Zhao2007,Attene2010}.

Global mesh repair methods address defects within a unified volumetric framework. Many approaches rely on voxel grids, signed distance fields, 
or isosurface extraction to reconstruct watertight meshes~\cite{CurlessLevoy1996}. Some studies, such as the work of \citet{Andujar2002}, 
illustrate the use of discrete solid representations to reduce topological defects, which is conceptually related to volumetric repair approaches.
Space carving and morphological techniques also address manifoldness and topological
inconsistencies~\cite{NooruddinTurk2003,Furukawa2007}.

Hybrid mesh repair methods attempt to combine the robustness of global approaches with the geometric fidelity of local corrections. Recent methods employ biharmonic fields~\cite{Argudo2015}, projection-based optimization~\cite{Huang2020}, and winding-number evaluations~\cite{GWN3D} to robustly distinguish interior and exterior regions.
Volumetric graph-cut methods formulate watertight reconstruction and inside--outside segmentation as discrete energy minimization on a background discretization~\cite{hornung2006robust,DiazziAttene2021,zheng2023visual}. The original GWN method also uses graph-cut segmentation, guided by winding-number evidence~\cite{Jacobson2013}. VolumeMesher uses constrained-face normals, while Visual-Preserving Mesh Repair first estimates patch orientations. Our method instead evaluates labeling-dependent test segments without using input or recovered face orientations. Hybrid strategies for NURBS models combine local correction with volumetric or protecting-ball reconstruction to address trimming defects~\cite{busaryev2009repairing,AmentaBern1999,Cheng2007}.

\section{Method}
\subsection{Problem Formulation}
Let $\mathcal{S}$ be a triangle surface embedded in a bounded volumetric cell complex $\mathcal{T}=(V,E,F,C)$, where $V$, $E$, $F$, and $C$ denote its vertices, edges, faces, and volumetric cells, respectively. The surface $\mathcal{S}$ coincides with the union of a subset $F_{\mathcal{S}}\subset F$ of cell faces, although the tessellations of $\mathcal{S}$ and $F_{\mathcal{S}}$ may differ. We call these the \emph{input-supported faces}. The surface $\mathcal{S}$ may contain holes, gaps, and self-intersections, and its triangles need not be consistently oriented. We assume that $\mathcal{S}$ provides sufficient geometric evidence to describe the shape of a solid.

Our objective is to assign every cell $c\in C$ a binary label
\begin{equation}
    x_c\in\{\texttt{IN},\texttt{OUT}\}.
\end{equation}
A labeling $\mathbf{x}=\{x_c\}$ defines the solid interpretation
\begin{equation}
    \Omega_{\mathrm{in}}(\mathbf{x})
    =\bigcup_{x_c=\texttt{IN}} c.
\end{equation}
Its boundary within the embedding is the interface
\begin{equation}
    \Gamma(\mathbf{x})
    =\{f\in F: \operatorname{adj}(f)=\{c,c'\},\ x_c\neq x_{c'}\},
    \label{eq:solid_interface}
\end{equation}
where $\operatorname{adj}(f)$ denotes the cells incident on $f$. We seek a labeling whose solid interpretation agrees as closely as possible with the geometric evidence in $\mathcal{S}$.

To find a good inside--outside classification, we proceed in four steps. We first define a measure of the defectiveness induced by an inside--outside labeling in \(\mathcal{T}\) in Section~\ref{subsubsec:offsets_defect_evidence}. Based on this measure, we derive an energy on labels of cells in  \(\mathcal{T}\) in Section~\ref{subsubsec:zero_offset_discrete_energy}. Section~\ref{subsec:graphcut} presents how the inside--outside classification is optimized. Finally, Section~\ref{subsec:boundary_extraction} describes how to extract a watertight mesh from the resulting labeling.

\subsection{Defect Evidence Energy}
\label{subsec:mutual_exposure}
Recall from Section~\ref{sec:intro} that a short segment between nearby inner and outer offsets should intersect a locally single-layer boundary once. Zero or multiple intersections indicate inconsistency, while longer segments indicate worse local cell labeling.

\subsubsection{Offsets and Defect Evidence}
\label{subsubsec:offsets_defect_evidence}
For a labeling $\mathbf{x}$, we call
\begin{equation}
    \Gamma_{\mathrm{ni}}(\mathbf{x})
    =\Gamma(\mathbf{x})\setminus F_{\mathcal{S}}
\end{equation}
the \emph{non-input interface}. The input-supported faces and non-input interface together form
\begin{equation}
    B(\mathbf{x})=F_{\mathcal{S}}\cup\Gamma_{\mathrm{ni}}(\mathbf{x}).
\end{equation}
Conceptually, we offset each side of $B(\mathbf{x})$ toward its incident cell by a small distance $a>0$ and assign it to an inner surface $W_a^I$ or an outer surface $W_a^O$ according to the cell's label. For any point $p$ on either surface, a \emph{test segment} is the segment from $p$ to its closest-point projection on the opposite surface. Its intersections with $\mathcal{S}$ evaluate the resulting separation of interior and exterior, as illustrated in Fig.~\ref{fig:single_cross_insight}.

Let $\phi_a(p\mid\mathbf{x})\in[0,1]$ be the pointwise defect-evidence coefficient determined by this segment. It is nonzero for zero or multiple intersections and long segments. The contribution of an area element $\mathrm{d}A(p)$ is $\phi_a(p\mid\mathbf{x})\,\mathrm{d}A(p)$. Integrating over both $W_a^I$ and $W_a^O$ gives the measure of defective region
\begin{equation}
    \mathcal{E}_a(\mathbf{x})
    =\sum_{\sigma\in\{I,O\}}
      \int_{W_a^\sigma(\mathbf{x})}
      \phi_a(p\mid\mathbf{x})\,\mathrm{d}A(p).
    \label{eq:continuous_wrap_energy}
\end{equation}

\subsubsection{Zero-Offset and Discrete Energy}
\label{subsubsec:zero_offset_discrete_energy}

\paragraph{Zero-offset half-face representation.}
Equation \ref{eq:continuous_wrap_energy} requires offset surfaces, but constructing offset surfaces is itself a difficult problem. However, we do not need to explicitly construct these offset surfaces. We observe that as the offset distance $a$ decreases, the defective-region measure becomes more accurate. The most accurate case is the limit \(a \to 0\), where the offset surfaces are \(W^I\) and \(W^O\). Geometrically, they coincide with the input surface and the inner and outer boundaries, differing only in orientation. To represent these zero-offset surfaces in the embedding \(\mathcal{T}\), we introduce half-faces. For an internal face \(f\) shared by cells \(c\) and \(c'\), a \emph{half-face} \(h=(f,c)\) is the copy of \(f\) associated with \(c\). It is oriented outward from \(c\) and inherits the label \(x_c\).

The full set of offset half-faces is
\begin{equation}
    W(\mathbf{x})=
    \{(f,c): f\in F_{\mathcal{S}}\cup\Gamma(\mathbf{x}),
    \ c\in\operatorname{adj}(f)\}.
    \label{eq:halfface_wrap}
\end{equation}
Both sides of every input-supported face are retained, whereas a non-input face contributes only when it belongs to $\Gamma_{\mathrm{ni}}$. The two offset half-face sets are represented by the labeled subsets
\begin{equation}
    \begin{aligned}
        W^{I}(\mathbf{x})&=\{h\in W(\mathbf{x}):x_{c(h)}=\texttt{IN}\},\\
        W^{O}(\mathbf{x})&=\{h\in W(\mathbf{x}):x_{c(h)}=\texttt{OUT}\}.
    \end{aligned}
\end{equation}

\begin{figure}[htbp]
    \centering
    \includegraphics[width=0.45\textwidth]{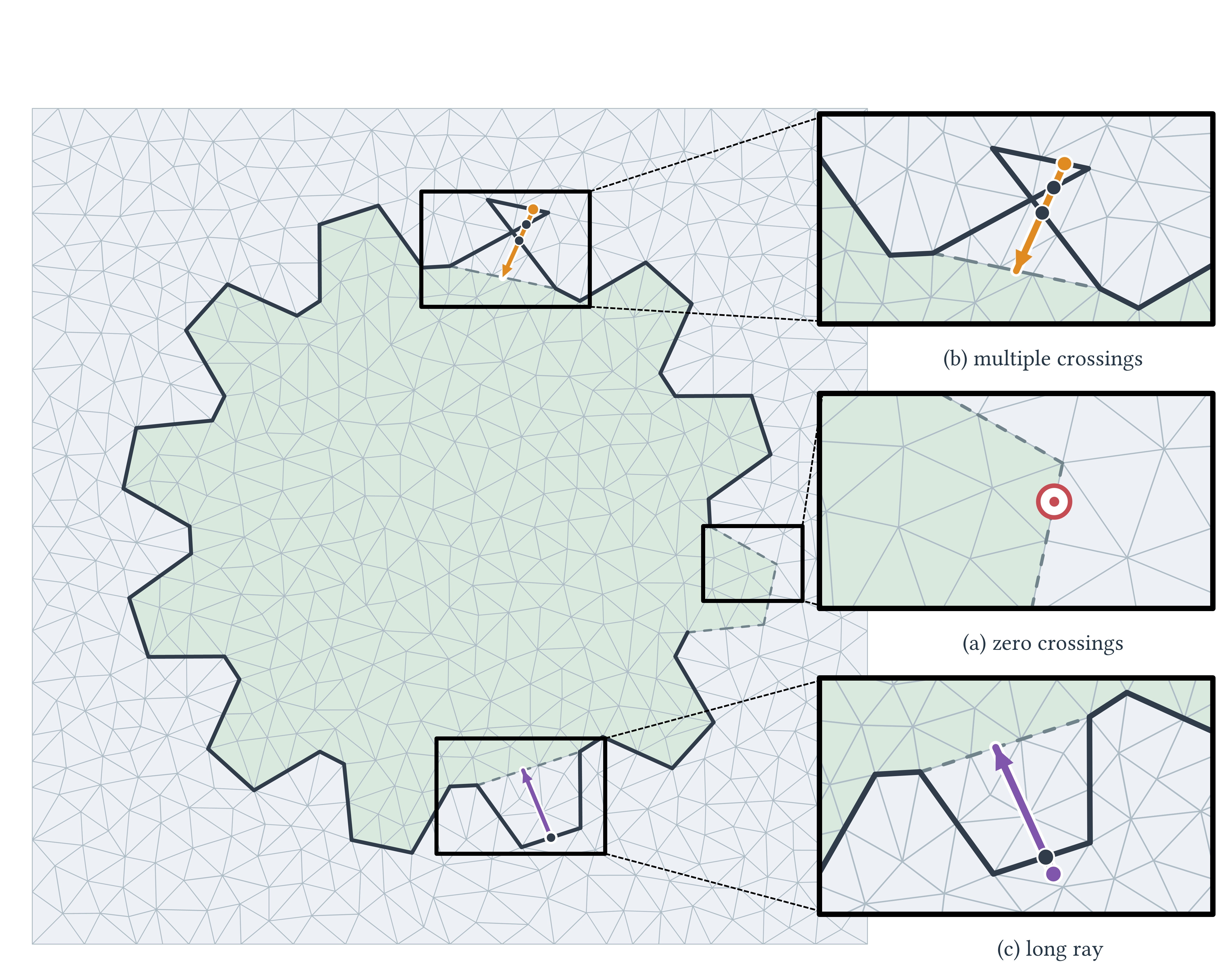}
    \caption{Zero-offset test segments on a two-dimensional embedding. Green and pale-blue cells are labeled \texttt{IN} and \texttt{OUT}; solid and dashed curves denote the input and non-input interface. (a) Coincident samples across a non-input interface give a zero-length segment with no input intersection. (b) A segment intersects overlapping input edges twice. (c) A long segment reaches a nonlocal opposite-offset target and intersects the input once.}
    \label{fig:zero_offset_test_segments}
\end{figure}

\paragraph{Sampled test segments.}
To evaluate Equation~\ref{eq:continuous_wrap_energy} efficiently, we approximate the area integral by using the centroid $q_h$ as the sole sample point of each half-face $h$. The two half-faces of a geometric face have coincident sample points but retain separate labels and test segments. For $h\in W^I$, we select the half-face $t(h)\in W^O$ whose centroid is nearest to $q_h$ and form the segment $r_h=[q_h,q_{t(h)}]$; the same construction applies from $W^O$ to $W^I$. This nearest-centroid search approximates closest-point projection onto the opposite offset. Unless the target is the coincident opposite half-face, we displace the origin toward the incident-cell centroid by $10^{-8}$ times the distance between the two centroids to reduce ambiguity at the source face. Let $\ell_h$ be the resulting segment length and let
\begin{equation}
    k_h=\mathcal{N}(r_h,\mathcal{S})
\end{equation}
be its intersection count with the embedded surface $\mathcal{S}$. For a nonzero segment ending on $\mathcal{S}$, the endpoint is counted only if $$\mathbf{d}_h\cdot\mathbf{n}_{\mathrm{target}}>0,$$ 
where $\mathbf{d}_h$ is the source-to-target segment direction and $\mathbf{n}_{\mathrm{target}}$ is the outward normal of the target half-face. This normal is induced by the incident cell, so the endpoint convention does not depend on input triangle orientations. Note that If the opposite offset half-face set is empty, we assign $k_h=0$ because no target is available.

\paragraph{Area-weighted defect evidence.}
For a single-intersection segment, we define the length weight
\begin{equation}
    \lambda_h
    =1-\exp\!\left(
      -\frac{\ell_h}{\max(\sqrt{A_h},\epsilon_A)}
    \right),
    \label{eq:long_ray_weight}
\end{equation}
where $\ell_h$ is the length of the segment, $A_h$ is the area of the half-face, and $\epsilon_A>0$ is a small numerical lower bound on the local length scale $\sqrt{A_h}$. The weight is zero at zero length and approaches one as the normalized segment length increases. The defect-evidence coefficient is defined as
\begin{equation}
    \phi(h\mid\mathbf{x})=
    \begin{cases}
        1, & k_h\ne 1,\\
        \lambda_h, & k_h=1,\ \ell_h>0,\\
        0, & \text{otherwise}.
    \end{cases}
    \label{eq:indicator}
\end{equation}
As illustrated in Fig.~\ref{fig:zero_offset_test_segments}(a)--(c). The sampled coefficient $\phi(h\mid\mathbf{x})$ represents the pointwise penalty over $h$. Writing $\phi_0(p,h\mid\mathbf{x})$ for that penalty on the zero-offset side, the one-point area quadrature is

For half-face $h$, the measure of local defective region is approximated as
\begin{equation}
    \int_h\phi_0(p,h\mid\mathbf{x})\,\mathrm{d}A(p)
    \;\approx\; A_h\phi(h\mid\mathbf{x}).
    \label{eq:halfface_quadrature}
\end{equation}
Summing the sampled contributions defines the discrete Defect Evidence Energy,
\begin{equation}
    E_{\mathrm{DE}}(\mathbf{x})
    =\sum_{h\in W(\mathbf{x})}A_h\phi(h\mid\mathbf{x}).
    \label{eq:discrete_wrap_energy}
\end{equation}
Let
\begin{equation}
    H_{\mathcal S}
    =\{(f,c):f\in F_{\mathcal S},\ c\in\operatorname{adj}(f)\},
\end{equation}
be the fixed set of half-faces supported by the input. Separating input-supported and non-input interface contributions gives
\begin{align}
    E_{\mathrm{DE}}(\mathbf{x})
    &=E_{\mathrm{input}}(\mathbf{x})
      +E_{\mathrm{pair}}(\mathbf{x}) \notag\\*
    &=\underbrace{\sum_{h\in H_{\mathcal S}}
        A_h\phi(h\mid\mathbf{x})}_{E_{\mathrm{input}}(\mathbf{x})}
      +\underbrace{2\!\sum_{\substack{f\in F\setminus F_{\mathcal S}\\
                         \operatorname{adj}(f)=\{c,c'\}}}
        \operatorname{Area}(f)\,[x_c\neq x_{c'}]}_{E_{\mathrm{pair}}(\mathbf{x})}.
    \label{eq:global_energy}
\end{align}
Minimizing only the area of $\Gamma_{\mathrm{ni}}$ gives the all-\texttt{OUT} labeling zero cost, so interior seeds or another constraint would be required to exclude this trivial solution. Our energy also evaluates labeling-dependent correspondences on input-supported faces. The all-\texttt{OUT} labeling therefore costs $2\sum_{f\in F_{\mathcal S}}\operatorname{Area}(f)$: both sides of each input-supported face incur the zero-intersection penalty.

\begin{figure}[htbp]
    \centering
    \includegraphics[width=\linewidth]{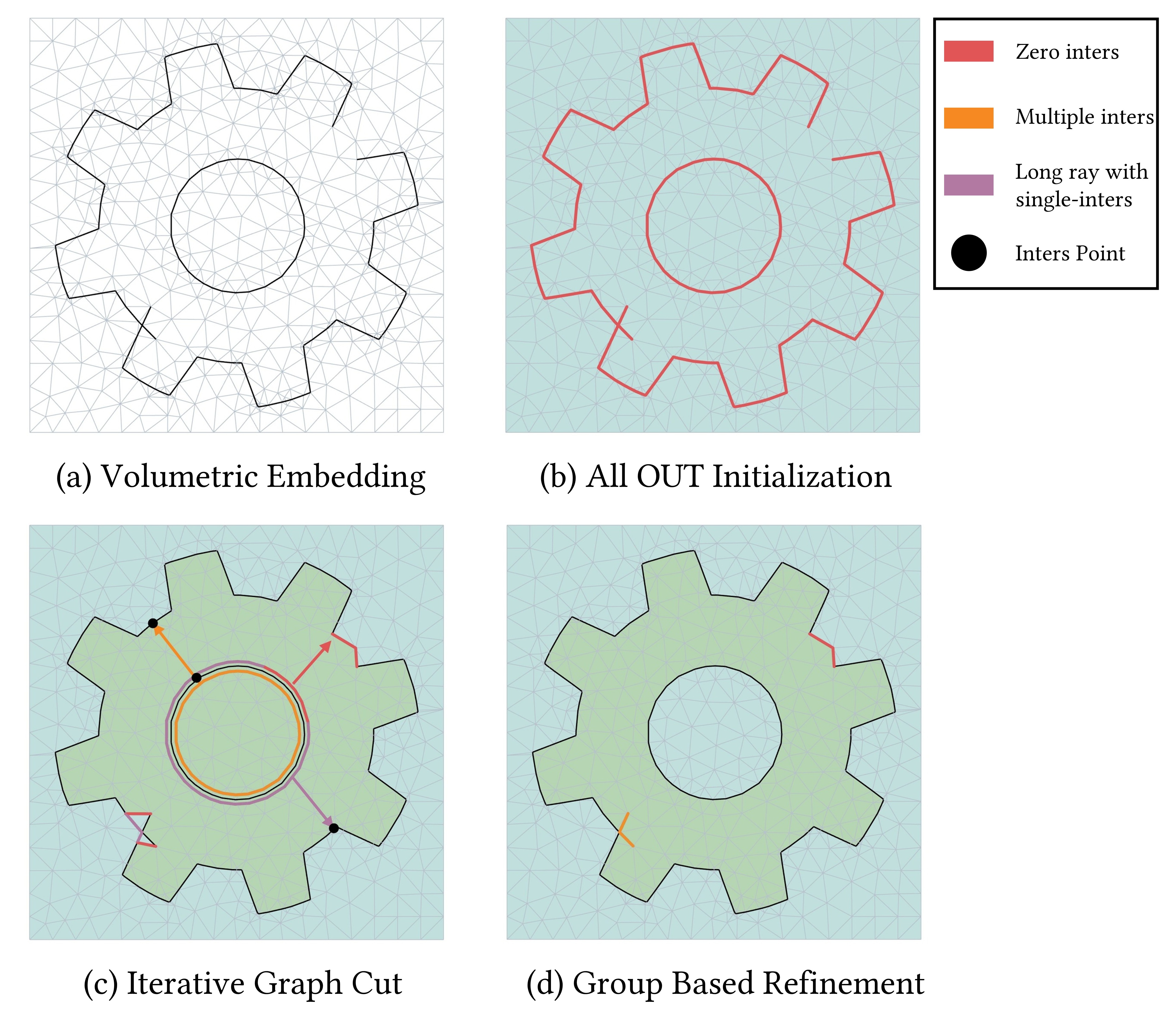}
    \caption{Defect-evidence optimization on a volumetric embedding. (a) Defective input (black) in a cell complex. (b) All-\texttt{OUT} initialization: with no inner-wrap target, input-supported half-faces incur zero-intersection penalties. (c) Iterative graph cut introduces \texttt{IN} cells (green). Red, orange, and purple arrows indicate zero-intersection, multiple-intersection, and long single-intersection segments, respectively. Black dots mark input intersections, abbreviated as ``inters'' in the legend. Non-input interface faces contribute pairwise costs. (d) Group-based refinement further decreases the true Defect Evidence Energy.}
    \Description{A four-panel two-dimensional schematic. Panel (a) shows a defective surface in a triangular background mesh. Panel (b) shows the all-OUT initialization with zero-intersection evidence on the input. Panel (c) shows an IN/OUT graph-cut proposal with zero-intersection, multiple-intersection, and long-segment evidence highlighted in different colors and intersection points in black. Panel (d) shows the labeling after group-based refinement.}
    \label{fig:method_overview}
\end{figure}

\subsection{Optimization}
\label{subsec:graphcut}
We minimize the discrete Defect Evidence Energy $E_{\mathrm{DE}}$ over the cell labels. A direct minimization is difficult because the nearest opposite-offset targets, test segments, and intersection counts all depend on the labeling $\mathbf{x}$, which makes Equation~\ref{eq:global_energy} highly nonconvex. We therefore adopt an alternating strategy. Each iteration first freezes the current opposite-offset correspondences and solves a graph-cut surrogate to obtain a candidate labeling. We then recompute the true energy for this candidate and apply group-based refinement to further reduce it, accepting only updates that strictly decrease $E_{\mathrm{DE}}$.

\subsubsection{Iterative Graph-Cut Proposals}
For the current labeling $\mathbf{x}^{(q)}$, we construct the half-faces set $W(\mathbf{x}^{(q)})$ in Equation~\ref{eq:halfface_wrap}, evaluate their test segments, and freeze the defect-evidence coefficients. We then build a binary graph on the dual of $\mathcal{T}$, with one node per cell. The source and sink represent \texttt{IN} and \texttt{OUT}, respectively. For each non-input face $f$ shared by cells $c$ and $c'$, an n-link of capacity
\begin{equation}
    2\operatorname{Area}(f)
\end{equation}
Cells on the computational boundary of $\mathcal{T}$ are fixed to \texttt{OUT} with an infinite weight to sink node.

Input-supported half-faces supply unary proposal costs. If a half-face currently contributes $e_h=A_h\phi(h\mid\mathbf{x}^{(q)})$, retaining its incident-cell label has cost $e_h$, while flipping the label has the complementary cost $A_h-e_h$. Summing these costs over the input-supported half-faces of cell $c$ defines $D_c(y_c\mid\mathbf{x}^{(q)})$ for a candidate label $y_c$. We encode these costs with source and sink t-links. The proposal energy is
\begin{equation}
    \widetilde E_q(\mathbf{y})
    =\sum_{c\in C}D_c(y_c\mid\mathbf{x}^{(q)})
    +\sum_{\substack{f\in F\setminus F_{\mathcal{S}}\\
                     \operatorname{adj}(f)=\{c,c'\}}}
       2\operatorname{Area}(f)\,[y_c\neq y_{c'}].
    \label{eq:standard_mrf}
\end{equation}
This frozen binary subproblem is submodular, so its minimum is obtained by max-flow/min-cut~\cite{maxflow}.

After each cut, we reconstruct the half-faces set and evaluate the true $E_{\mathrm{DE}}$. We accept the proposed labeling only if its true energy is strictly lower than that of the current labeling, then use the updated projections to construct the next proposal. Otherwise, we discard the proposal, retain the current labeling, and end the graph-cut phase. The graph-cut phase terminates when no proposal strictly decreases the true energy.

\subsubsection{Group-Based Refinement}
\paragraph{Groups and greedy flips.}
When the graph-cut phase terminates because no proposal strictly decreases the true energy, we switch to group-based refinement. We define a \emph{group} as a maximal set of same-label cells connected through non-input faces. A group flip switches every cell in a movable group to the opposite label. We greedily accept the individual flip with the largest strict decrease in the true $E_{\mathrm{DE}}$. Note that any group containing a computational-boundary cell remains fixed to \texttt{OUT}. 

\paragraph{Variable-depth search.}
Single-group flips can become trapped when no individual flip decreases the energy. To escape such local minima, we use a Kernighan--Lin-style variable-depth search that evaluates sequences of group flips rather than isolated ones.

Starting from the current labeling, we iteratively select the movable group whose flip, together with all previously selected flips, yields the lowest energy. Each selected group is then locked and cannot be chosen again during the search. The greedy selection may temporarily increase the energy, which allows the search to pass through unfavorable intermediate states and reach improvements that are unavailable through single-group descent. After building a sequence of $m$ flips, we evaluate every prefix of this sequence and retain the prefix with the lowest energy. This candidate is accepted only if its energy is strictly lower than that of the starting labeling; otherwise, we discard the entire sequence and retain the starting labeling.

\paragraph{Incremental evaluation and intersection cache.}
Candidate evaluation updates only half-faces whose presence or test-segment projection is affected by the flip, reusing all unaffected energy contributions. Since $\mathcal S$ is fixed, intersection counts are cached by source--target half-face pairs. Let $E$ be the current true energy, $D$ the affected half-face set, and $e_h$ and $e'_h$ the old and new contributions of $h$. The candidate energy is
\begin{equation}
    E'=E-\sum_{h\in D}e_h+\sum_{h\in D}e'_h,
    \label{eq:incremental_group_energy}
\end{equation}
with absent half-faces assigned zero contribution. These strategies reduce evaluation cost without affecting the correctness.

\subsubsection{Major Iteration and Termination}
Each major iteration starts by saving the current labeling and its energy $E_{\mathrm{old}}$. We run iterative graph cut followed by group-based refinement, then fully evaluate the resulting energy $E_{\mathrm{new}}$. The new labeling is accepted only if $E_{\mathrm{new}}<E_{\mathrm{old}}$, and the next major iteration starts from the accepted labeling. Otherwise, we restore the starting labeling and terminate. After an accepted update, we also terminate when the relative decrease satisfies
\begin{equation}
    \frac{E_{\mathrm{old}}-E_{\mathrm{new}}}
    {\max(|E_{\mathrm{old}}|,\epsilon)}\leq\tau,
    \label{eq:approximate_convergence}
\end{equation}
where $\epsilon>0$ safeguards the denominator and $\tau>0$ is a convergence tolerance. In our implementation, $\tau$ is set $10^{-3}$.

Since each accepted update strictly decreases the true energy and the number of cell labelings is finite, the optimization terminates after finitely many accepted updates. However, the highly nonconvex objective offers no guarantee that this procedure reaches a global minimum.

\subsection{Boundary Extraction and Postprocessing}
\label{subsec:boundary_extraction}
We extract the interface $\Gamma(\mathbf{x})$ defined in Equation~\ref{eq:solid_interface} and orient its faces outward from the \texttt{IN} cells. For a valid embedding with no flipped or degenerate cells, the extracted interface is closed and self-intersection-free. If no cell is labeled \texttt{IN}, the extracted mesh is empty.

\paragraph{Non-manifold refinement.}
The interface may contain non-manifold vertices and edges. Since these singularities belong to the boundaries of \texttt{IN} cells, they can be removed by locally carving the \texttt{IN} region. For a tetrahedral embedding, we subdivide the inside simplices incident to each singularity to separate it from the retained inside region, then relabel the resulting cells that remain incident to the singularity as \texttt{OUT}. The refinement process consists only of conforming subdivisions, which is robust as long as the subdivisions remain nondegenerate. The inset illustrates this carving operation in two dimensions.

Let $\Gamma_0$ denote the interface before refinement, and let $V_{\mathrm{nm}}$ contain its non-manifold vertices, including the endpoints of non-manifold edges. If cells incident to vertices in $V_{\mathrm{nm}}$ are polyhedral, we first tetrahedralize them using a consistent triangulation of shared faces. The following subdivision and relabeling rule operates on the resulting tetrahedra.

\begin{wrapfigure}[15]{r}{0.37\columnwidth}
    \centering
    \includegraphics[width=\linewidth]{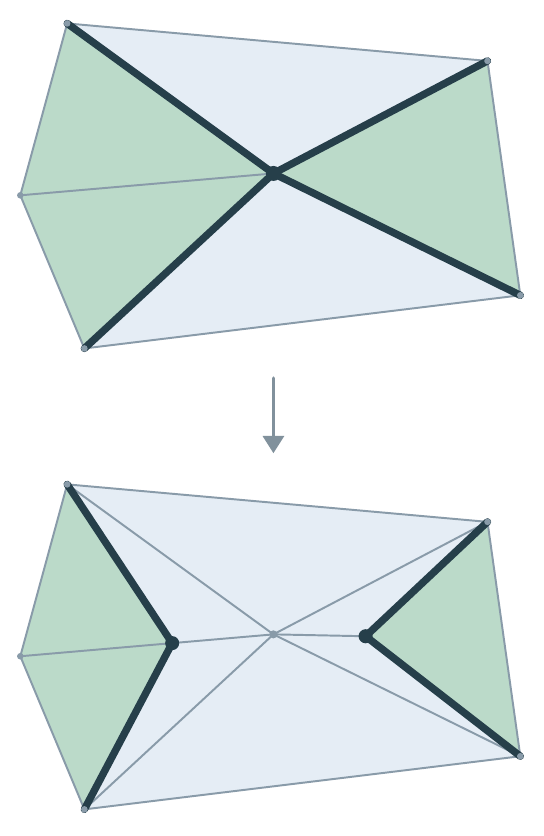}
\end{wrapfigure}
For a target vertex $v$, let $\mathcal I_v$ be its incident \texttt{IN} tetrahedra. An incident edge or triangle of $v$ is called \emph{inside} if it belongs to at least one tetrahedron in $\mathcal I_v$ and does not belong to the current interface $\Gamma$. Let $\mathcal E_v$ be the set of inside edges incident to $v$; $\mathcal F_v$ be the set of inside triangles incident to $v$ that contain no edge in $\mathcal E_v$; and $\mathcal C_v$ be the set of the tetrahedra of $\mathcal I_v$ that contain neither an edge of $\mathcal E_v$ nor a triangle of $\mathcal F_v$. We subdivide $\mathcal E_v$, $\mathcal F_v$, and $\mathcal C_v$ in order. Each stellar subdivision inserts a point in the relative interior of the selected simplex and consistently subdivides all incident tetrahedra. For a selected simplex $\sigma$, we place the new point at
\begin{equation}
    p=(1-\eta_{\mathrm{nm}})v+\eta_{\mathrm{nm}}b_\sigma,
    \qquad 0<\eta_{\mathrm{nm}}<1,
    \label{eq:manifold_split_point}
\end{equation}
where $b_\sigma$ is the barycenter of the other vertices of $\sigma$. After all selected subdivisions, we relabel every \texttt{IN} child tetrahedron still containing $v$ as \texttt{OUT}. This removes $v$ from the interface and replaces its incident boundary patches with faces of the refined embedding.

This construction removes the target singularity without creating new non-manifold vertices or exposing existing inside vertices. Theorem~\ref{thm:manifold_refinement} establishes that one traversal suffices and bounds the geometric change relative to $\Gamma_0$. Its proof appears in Appendix~\ref{app:manifold_refinement}.

\begin{theorem}[Manifold refinement]
\label{thm:manifold_refinement}
Let $\mathcal T_0$ be a finite, geometrically embedded conforming tetrahedral complex with nondegenerate cells whose realization is a three-dimensional piecewise-linear manifold. Each tetrahedral cell is labeled \textnormal{\texttt{IN}} or \textnormal{\texttt{OUT}}, and the union $\Omega_0$ of the \textnormal{\texttt{IN}} cells is nonempty and lies strictly inside the computational domain. Let $\Gamma_0$ be the initial IN/OUT interface, and let $V_{\mathrm{nm}}$ contain its non-manifold vertices and the endpoints of its non-manifold edges. A single traversal of $V_{\mathrm{nm}}$ using the subdivision and relabeling rule above yields a closed, embedded piecewise-linear two-manifold $\Gamma_N$ without self-intersections, where $\Gamma_N$ is the IN/OUT interface after refinement.
\end{theorem}

\section{Experiments}
\label{sec:experiments}

\subsection{Implementation}
We run our method on a workstation equipped with an AMD Ryzen 9 9900X CPU and 64 GB of RAM. We use OpenCASCADE (OCCT)~\cite{occt_software} to tessellate CAD-derived inputs, and cinolib~\cite{cinolib} and libigl~\cite{libigl} for mesh processing.

We implement the same inside--outside classifier on tetrahedral embeddings generated by fTetWild~\cite{hu2020fast} and polyhedral embeddings generated by VolumeMesher~\cite{DiazziAttene2021}. We denote these configurations by Ours (Tet) and Ours (Poly), respectively. Both embedding backends use their default input parameters. VolumeMesher constructs an embedding conforming to the original input geometry, whereas fTetWild permits geometric approximation. In both configurations, the classifier uses the surface represented by the input-supported cell faces.

\subsection{Inside--Outside Classification}
\label{sec:validation}

We evaluate inside--outside classification by introducing controlled random corruptions into watertight models and measuring volumetric overlap between the predicted and reference interiors. We use the clean references only for evaluation.

\paragraph{Controlled benchmark.}
The benchmark contains 100 randomly selected watertight manifold reference solids: 50 from ABC~\cite{Koch_2019_CVPR} and 50 from Thingi10K~\cite{Thingi10K}. Each clean boundary defines a ground-truth solid $\Omega^*$.

For both datasets, we create holes by randomly deleting faces. The deleted-area ratio is $\rho_H=A_{\mathrm{del}}/A_{\mathrm{ref}}$, where $A_{\mathrm{del}}$ is the deleted area and $A_{\mathrm{ref}}$ is the reference surface area. The three levels target approximately $1\%$, $5\%$, and $10\%$. For boundary representation (B-rep) models in ABC, we create self-intersections by selecting adjacent faces, expanding their parametric boundaries, and tessellating the resulting surfaces. The face-area expansion ratio is $\rho_{\mathrm{ext}}=A_{\mathrm{after}}/A_{\mathrm{before}}-1$, where the areas are the total B-rep face areas after and before expansion. Its three levels target approximately $10\%$, $15\%$, and $20\%$. Mixed variants combine the level-2 hole and self-intersection procedures.

To create orientation variants, we first create level-2 holes, then cluster faces into patches and randomly reverse selected patches. The reversed-area fraction $\alpha$ is the area of reversed patches divided by the input surface area, with targets of approximately $10\%$, $30\%$, and $50\%$. Table~\ref{tab:dataset_protocol} summarizes the resulting 800 inputs, with one variant per reference at each listed level.

\begin{table}[!tp]
    \caption{Controlled benchmark. ``Level parameter'' gives the approximate target used to generate each level. ``Inputs'' counts defective variants rather than independent reference shapes.}
    \label{tab:dataset_protocol}
    \centering
    \small
    \resizebox{0.46\textwidth}{!}{%
    \begin{tabular}{llcc}
        \toprule
        Dataset & Variant & Level parameter & Inputs \\
        \midrule
        ABC & Hole & Deleted-area ratio $\rho_H\approx1\%,5\%,10\%$ & 150 \\
        ABC & Self-intersection & Face-area expansion ratio $\rho_{\mathrm{ext}}\approx10\%,15\%,20\%$ & 150 \\
        ABC & Mixed & Level-2 hole \& level-2 self-intersection & 50 \\
        ABC & Orientation & Reversed-area fraction $\alpha\approx10\%,30\%,50\%$ & 150 \\
        Thingi10K & Hole & Deleted-area ratio $\rho_H\approx1\%,5\%,10\%$ & 150 \\
        Thingi10K & Orientation & Reversed-area fraction $\alpha\approx10\%,30\%,50\%$ & 150 \\
        \bottomrule
    \end{tabular}}
\end{table}

\paragraph{Comparison methods.}
We compare Ours (Tet) and Ours (Poly) with exterior flood filling (FF), generalized winding number thresholding (GWN)~\cite{Jacobson2013}, and VolumeMesher (VM)~\cite{DiazziAttene2021}. FF uses three spatial thresholds, $L/100$, $L/300$, and $L/1000$, where $L$ is the input bounding-box diagonal. Our GWN baseline uses a threshold of $0.5$, without the graph-cut optimization of the original method. VM uses its default settings.

\paragraph{Classification metrics.}
Let $D$ denote the domain covered by an evaluation embedding, and let $\widehat\Omega$ and $\Omega^*$ be the predicted and reference \texttt{IN} regions within $D$. Their intersection, excess prediction, and missed interior have volumes
\begin{align}
    V_{\mathrm{TP}}&=\operatorname{Vol}(\widehat\Omega\cap\Omega^*),\nonumber\\
    V_{\mathrm{FP}}&=\operatorname{Vol}(\widehat\Omega\setminus\Omega^*),\nonumber\\
    V_{\mathrm{FN}}&=\operatorname{Vol}(\Omega^*\setminus\widehat\Omega).
    \label{eq:volume_confusion}
\end{align}
The intersection over union measures volumetric overlap:
\begin{equation}
    \operatorname{IoU}_{\mathrm{IN}}
    =\frac{V_{\mathrm{TP}}}
    {V_{\mathrm{TP}}+V_{\mathrm{FP}}+V_{\mathrm{FN}}}.
    \label{eq:iou_metric}
\end{equation}
The normalized symmetric-difference error is
\begin{equation}
    e_{\triangle}
    =\frac{V_{\mathrm{FP}}+V_{\mathrm{FN}}}
    {\operatorname{Vol}(\Omega^*)}.
    \label{eq:symmetric_difference_metric}
\end{equation}
Higher IoU and lower $e_{\triangle}$ indicate better volumetric agreement. We estimate these volumes by summing volume-weighted samples whose predicted and reference labels place them in the corresponding sets. Substituting the estimates into Equations~\ref{eq:iou_metric} and~\ref{eq:symmetric_difference_metric} gives the sampled metrics within $D$. Each table entry is the arithmetic mean of the per-input metric values in the indicated subset.

We estimate these volumes using volume-weighted sampling within the evaluation embedding. Tetrahedral cells are sampled directly, while polyhedral cells are subdivided into tetrahedra solely for evaluation. We draw a fixed number of uniformly distributed points within each tetrahedron and assign each point a weight equal to the tetrahedron's volume divided by its sample count. At each point, we compare the predicted inside--outside state with the reference state obtained by a point-in-solid query on the clean watertight mesh. Summing the weights of samples inside both solids, inside only the prediction, or inside only the reference estimates $V_{\mathrm{TP}}$, $V_{\mathrm{FP}}$, and $V_{\mathrm{FN}}$, respectively. Substituting these estimates into Equations~\ref{eq:iou_metric} and~\ref{eq:symmetric_difference_metric} gives the sampled metrics within $D$. Each table entry is the arithmetic mean of the per-input metric values in the indicated subset.

\begin{figure*}[!tp]
    \centering
    \includegraphics[width=\textwidth]{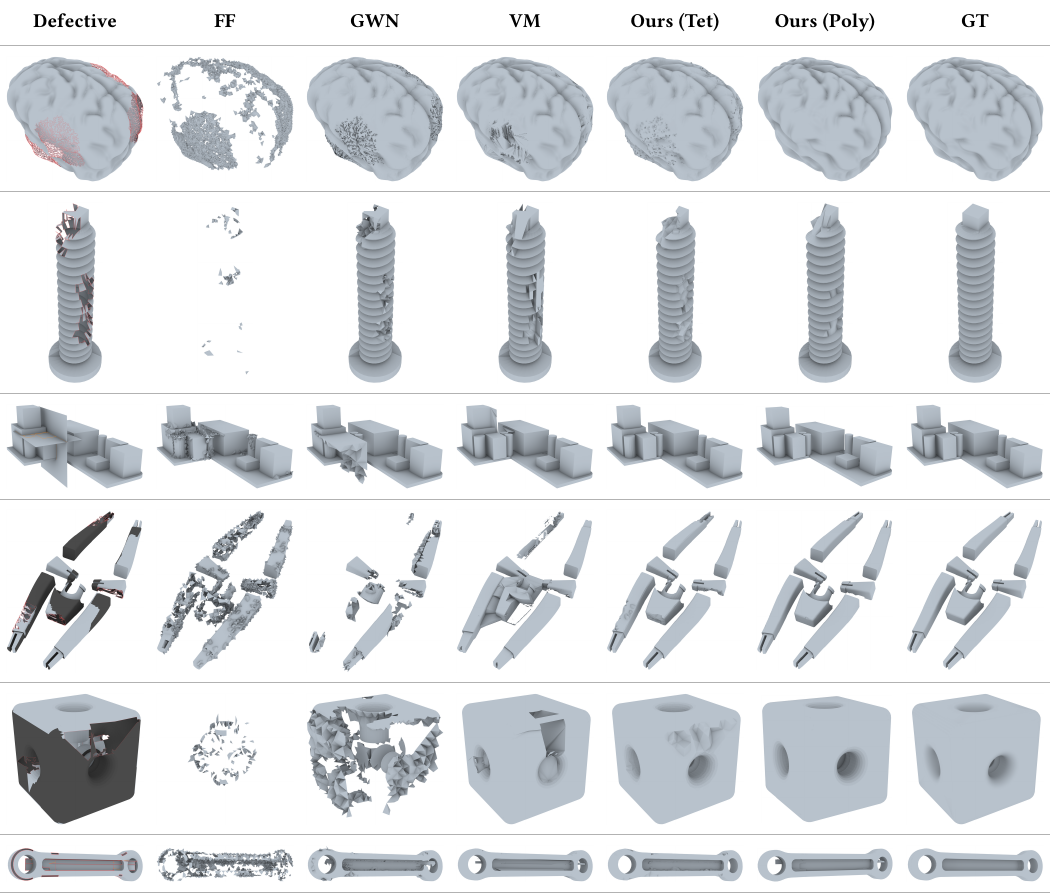}
    \caption{Comparisons of the boundary of inner cells under controlled defects. From left to right: defective input, FF with threshold $L/300$, GWN thresholding at $0.5$, VM, Ours (Tet), Ours (Poly), and the ground truth (GT), where $L$ is the bounding-box diagonal. Our two variants use fTetWild tetrahedral and VolumeMesher polyhedral embeddings, respectively. Red curves mark open boundaries, orange curves mark intersections between faces, and black shading indicates back-facing faces. From top to bottom: two level-3 hole cases, one level-3 self-intersection case, two level-3 orientation variants, and one mixed-defect case. Ours (Poly) most closely resembles GT in the first five examples but retains redundant geometry in the last.}
    \label{fig:compare}
\end{figure*}

\begin{table*}[!tp]
    \caption{Mean sampled $\operatorname{IoU}_{\mathrm{IN}}$ under geometric corruptions and orientation changes; higher is better. FF thresholds use the bounding-box diagonal $L$.}
    \label{tab:main_labeling}
    \label{tab:orientation_labeling}
    \centering
    \small
    \setlength{\tabcolsep}{4pt}
    \begin{tabular*}{\textwidth}{@{\extracolsep{\fill}}lcccccccccc@{}}
        \toprule
        & \multicolumn{7}{c}{Geometric corruptions} & \multicolumn{3}{c}{Orientation variants} \\
        \cmidrule(lr){2-8}\cmidrule(lr){9-11}
        & \multicolumn{3}{c}{Hole ($\rho_H$)} & \multicolumn{3}{c}{Self-intersection ($\rho_{\mathrm{ext}}$)} & Mixed & \multicolumn{3}{c}{Reversed-area fraction $\alpha$} \\
        \cmidrule(lr){2-4}\cmidrule(lr){5-7}\cmidrule(lr){9-11}
        Method & $1\%$ & $5\%$ & $10\%$ & $10\%$ & $15\%$ & $20\%$ & Level 2 & $10\%$ & $30\%$ & $50\%$ \\
        \midrule
        FF ($L/100$)  & 0.481 & 0.362 & 0.343 & 0.605 & 0.592 & 0.579 & 0.374 & 0.358 & 0.358 & 0.358 \\
        FF ($L/300$)  & 0.226 & 0.211 & 0.200 & 0.865 & 0.843 & 0.845 & 0.248 & 0.212 & 0.212 & 0.212 \\
        FF ($L/1000$) & 0.106 & 0.098 & 0.096 & 0.748 & 0.685 & 0.613 & 0.102 & 0.098 & 0.098 & 0.098 \\
        GWN                   & 0.979 & 0.959 & 0.921 & 0.989 & 0.982 & 0.978 & 0.940 & 0.699 & 0.305 & 0.123 \\
        VM          & 0.987 & 0.962 & 0.918 & 0.938 & 0.916 & 0.884 & 0.841 & 0.897 & 0.812 & 0.672 \\
        Ours (Tet)            & 0.987 & 0.955 & 0.892 & 0.992 & 0.990 & 0.986 & 0.922 & 0.954 & 0.954 & 0.954 \\
        Ours (Poly)           & 0.992 & 0.952 & 0.898 & 0.995 & 0.986 & 0.983 & 0.929 & 0.958 & 0.958 & 0.958 \\
        \bottomrule
    \end{tabular*}
\end{table*}

\begin{table}[!htbp]
    \caption{Mean reference-normalized symmetric-difference error, lower is better and values may exceed one.}
    \label{tab:main_labeling_error}
    \centering
    \footnotesize
    \setlength{\tabcolsep}{2pt}
    \resizebox{\linewidth}{!}{%
    \begin{tabular}{@{}lcccccc@{}}
        \toprule
        & & \multicolumn{2}{c}{Geometric corruptions} & \multicolumn{2}{c}{Orientation variants} \\
        \cmidrule(lr){2-4}\cmidrule(lr){5-7}
        Method & Hole & Self-int. & Mixed & $10\%$ & $30\%$ & $50\%$ \\
        \midrule
        FF ($L/100$) & 1.113 & 1.214 & 1.455 & 1.159 & 1.153 & 1.160 \\
        FF ($L/300$)  & 0.842 & 0.237 & 0.860 & 0.843 & 0.843 & 0.843 \\
        FF ($L/1000$) & 0.902 & 0.322 & 0.904 & 0.904 & 0.904 & 0.905 \\
        GWN               & 0.048 & 0.018 & 0.066 & 0.394 & 1.300 & 2.102 \\
        VM      & 0.050 & 0.109 & 0.219 & 0.166 & 0.360 & 0.893 \\
        Ours (Tet)        & 0.056 & 0.011 & 0.080 & 0.049 & 0.049 & 0.049 \\
        Ours (Poly)       & 0.104 & 0.013 & 0.079 & 0.107 & 0.107 & 0.107 \\
        \bottomrule
    \end{tabular}}
\end{table}

\paragraph{Volumetric agreement.}
Table~\ref{tab:main_labeling} reports mean sampled $\operatorname{IoU}_{\mathrm{IN}}$ for geometric corruptions and orientation variants. Table~\ref{tab:main_labeling_error} reports mean $e_{\triangle}$, pooling severity levels within each geometric corruption. Without injected orientation errors, both configurations of our method achieve mean IoU comparable to GWN and VM, with slightly lower values for level-3 holes. As deleted area increases from $1\%$ to $10\%$, mean hole IoU decreases from $0.987$ to $0.892$ for Ours (Tet) and from $0.992$ to $0.898$ for Ours (Poly). Section~\ref{sec:limitations} discusses the ambiguity introduced by large openings and thin geometry. Both configurations maintain high IoU across self-intersection levels: at $20\%$ expansion, mean IoU is $0.986$ for Ours (Tet) and $0.983$ for Ours (Poly), compared with $0.978$ for GWN and $0.884$ for VM. On mixed defects, our values are $0.922$ and $0.929$, comparable to GWN's $0.940$ and above VM's $0.841$.

Flood filling shows a trade-off between corruption types. At $L/300$, mean IoU ranges from $0.843$ to $0.865$ for self-intersections but from $0.200$ to $0.226$ for holes. At $L/100$, hole IoU increases to between $0.343$ and $0.481$, while self-intersection IoU falls to between $0.579$ and $0.605$. No tested threshold performs well on both corruption types.

Across all orientation variants, Ours (Tet) and Ours (Poly) achieve mean $e_{\triangle}$ values of $0.049$ and $0.107$, respectively, below all other methods in Table~\ref{tab:main_labeling_error}. Their mean IoU values are similar, with neither embedding consistently outperforming the other.

Fig.~\ref{fig:compare} shows extracted boundaries on six inputs with holes, self-intersections, inconsistent orientations, or mixed defects. Flood filling uses $L/300$ and produces fragmented boundaries in several rows. Both embedding configurations preserve the main shape across these examples, with Ours (Poly) most closely resembling the references in the first five rows. For the orientation variants in the fourth and fifth rows, both configurations retain more of the main shape than GWN and VM, which lose substantial surface regions or alter prominent features. In the mixed-defect example in the last row, Ours (Poly) retains redundant geometry in the openings and central recess.

\paragraph{Orientation independence.}
Tables~\ref{tab:orientation_labeling} and~\ref{tab:main_labeling_error} report the patch-reversal experiment. At approximately $10\%$, $30\%$, and $50\%$ reversed area, mean IoU remains $0.954$ for Ours (Tet) and $0.958$ for Ours (Poly) at the reported precision. Their mean $e_{\triangle}$ values remain $0.049$ and $0.107$, respectively. From the lowest to the highest reversal level, GWN's mean IoU decreases from $0.699$ to $0.123$, and VM's from $0.897$ to $0.672$. Our classification accuracy remains stable over the tested orientation levels with either embedding. Flood filling is also orientation-independent but produces large classification errors on these inputs.

\subsection{Ablation Study}

We examine the effects of tetrahedral embedding resolution and the three penalties in the Defect Evidence Energy on 50 Thingi10K level-2 hole inputs. Table~\ref{tab:ablation_summary} reports mean and median sampled $\operatorname{IoU}_{\mathrm{IN}}$ over completed runs.

\begin{table}[!htbp]
    \caption{Ablation study on 50 Thingi10K level-2 hole inputs. Left: Ours(Tet) with different embedding resolution. Right: Ours(Tet) with different energy penalties.}
    \label{tab:ablation_summary}
    \label{tab:resolution_ablation}
    \label{tab:ablation}
    \centering
    \footnotesize
    \setlength{\tabcolsep}{2pt}
    \begin{tabular*}{\linewidth}{@{\extracolsep{\fill}}lcc@{\hspace{8pt}}lcc@{}}
        \toprule
        \multicolumn{3}{c}{Resolution} & \multicolumn{3}{c}{Penalty ablation} \\
        \cmidrule(lr){1-3}\cmidrule(lr){4-6}
        $h/L$ & \shortstack{Mean\\IoU} & \shortstack{Median\\IoU} & Active penalties & \shortstack{Mean\\IoU} & \shortstack{Median\\IoU} \\
        \midrule
        0.05 & 0.9521 & 0.9800 & Zero-intersection & 0.5932 & 0.8796 \\
        0.10 & 0.9452 & 0.9753 & + Multiple-intersection & 0.9125 & 0.9788 \\
        0.20 & 0.9431 & 0.9749 & + long-segment & 0.9521 & 0.9800 \\
        \bottomrule
    \end{tabular*}
\end{table}

\paragraph{Embedding resolution.}
We vary the requested fTetWild ideal edge length, using $h/L=0.05$, $0.10$, and $0.20$. In Table~\ref{tab:resolution_ablation}, mean IoU decreases from $0.9521$ to $0.9431$ and median IoU from $0.9800$ to $0.9749$. Despite the fourfold change in target edge length, mean IoU varies by less than one percentage point. Classification accuracy is therefore relatively insensitive to embedding resolution over the tested range.

\paragraph{Penalty ablation.}
We fix the default resolution at $h/L=0.05$ and compare three versions of the energy using Ours (Tet). Each retains the zero-intersection penalty; the second adds the multiple-intersection penalty, and the full method also includes the long-segment penalty. All variants use the same embedding for each input. In Table~\ref{tab:ablation}, adding the multiple-intersection penalty increases mean IoU from $0.5932$ to $0.9125$ and median IoU from $0.8796$ to $0.9788$. Adding the long-segment penalty further increases them to $0.9521$ and $0.9800$, respectively. The zero-intersection penalty alone is thus insufficient for accurate classification on this benchmark. Both added penalties improve mean IoU substantially, with the multiple-intersection penalty providing the larger gain. Compared with the modest resolution sensitivity, these gains indicate that classification accuracy depends more strongly on the penalties over the tested settings.

\begin{table*}[!tp]
    \caption{Repair results on successfully generated repaired meshes. OB, NMV, NME, and SI are cumulative totals, while other entries are mean values. Bold underlined values are \underline{\textbf{best}}, and bold values are \textbf{second best}.}
    \label{tab:boundary_output}
    \label{tab:repair_runtime}
    \label{tab:runtime_scale}
    \centering
    \small
    \resizebox{\textwidth}{!}{%
    \begin{tabular}{l|cccccccccc}
        \toprule
        Method & OB $\downarrow$ & NMV $\downarrow$ & NME $\downarrow$ & SI $\downarrow$ & $\operatorname{CD}_1\downarrow$ & $\operatorname{CD}_2\downarrow$ & $H_s\downarrow$ & NC $\uparrow$ & $\bar q\uparrow$ & runtime (s) $\downarrow$ \\
        \midrule
        Ours(Tet) & \underline{\textbf{0}} & \underline{\textbf{0}} & \underline{\textbf{0}} & \underline{\textbf{0}} & \textbf{0.004704} & \textbf{0.013199} & \textbf{0.113771} & \textbf{0.961032} & \textbf{0.785219} & 31.935\\
        Ours(Poly) & \underline{\textbf{0}} & \underline{\textbf{0}} & \underline{\textbf{0}} & \underline{\textbf{0}} & \underline{\textbf{0.004435}} & \underline{\textbf{0.012758}} & \underline{\textbf{0.110979}} & \underline{\textbf{0.965081}} & 0.426012 & 7.313\\
        fTetWild & \underline{\textbf{0}} & 87,603 & 276,385 & \underline{\textbf{0}} & 0.042650 & 0.075597 & 0.276935 & 0.846771 & \underline{\textbf{0.849295}} & 14.710\\
        MeshFix & 92 & \underline{\textbf{0}} & \underline{\textbf{0}} & 31,055 & 0.083353 & 0.143440 & 0.447644 & 0.819720 & 0.541512 & \textbf{0.992}\\
        VM & \textbf{30} & \textbf{12,298} & \textbf{48,786} & \textbf{8,345} & 0.016122 & 0.031718 & 0.162212 & 0.865977 & 0.455464 & \underline{\textbf{0.331}}\\
        \bottomrule
    \end{tabular}}
\end{table*}

\subsection{Mesh Watertightization}
\label{sec:mesh_repair}

We evaluate the repaired meshes $R$ constructed using the boundary extraction and postprocessing described in Section~\ref{subsec:boundary_extraction}. We randomly select shapes from ShapeNet and Thingi10K as inputs to BPT~\cite{Weng2025BPT} and MeshAnything V2~\cite{Chen2024MeshAnythingV2}. BPT generates 429 meshes: 265 from ShapeNet and 164 from Thingi10K. MeshAnything V2 generates 1,938 meshes: 298 from ShapeNet and 1,640 from Thingi10K. The resulting 2,367 generated meshes serve as the defective inputs and the geometric references for evaluating repaired outputs.

\paragraph{Comparison.}
We compare Ours (Tet) and Ours (Poly) with the native repair outputs of fTetWild~\cite{hu2020fast}, MeshFix~\cite{Attene2010}, and VM~\cite{DiazziAttene2021}. The fTetWild baseline uses its default repair settings. OB (open boundary) counts boundary edges; NMV (non-manifold vertex) and NME (non-manifold edge) count the corresponding non-manifold elements; and SI (self-intersection pair) counts unordered intersecting triangle pairs. Self intersection are tested using exact predicates~\cite{Shewchuk_exact}.

$\operatorname{CD}_1$ and $\operatorname{CD}_2$ denote the bidirectional L1 and root-mean-square L2 Chamfer distances, and $H_s$ denotes the sampled bidirectional Hausdorff distance. We use area-weighted sampling with 100,000 points on each surface, and distances retain the input coordinate scale. NC denotes orientation-insensitive normal consistency, using absolute normal dot products, and $\bar q$ denotes per-mesh mean triangle quality. Lower distances and higher normal consistency and triangle quality indicate better results.

\begin{figure*}[!tp]
    \centering
    \includegraphics[width=\textwidth]{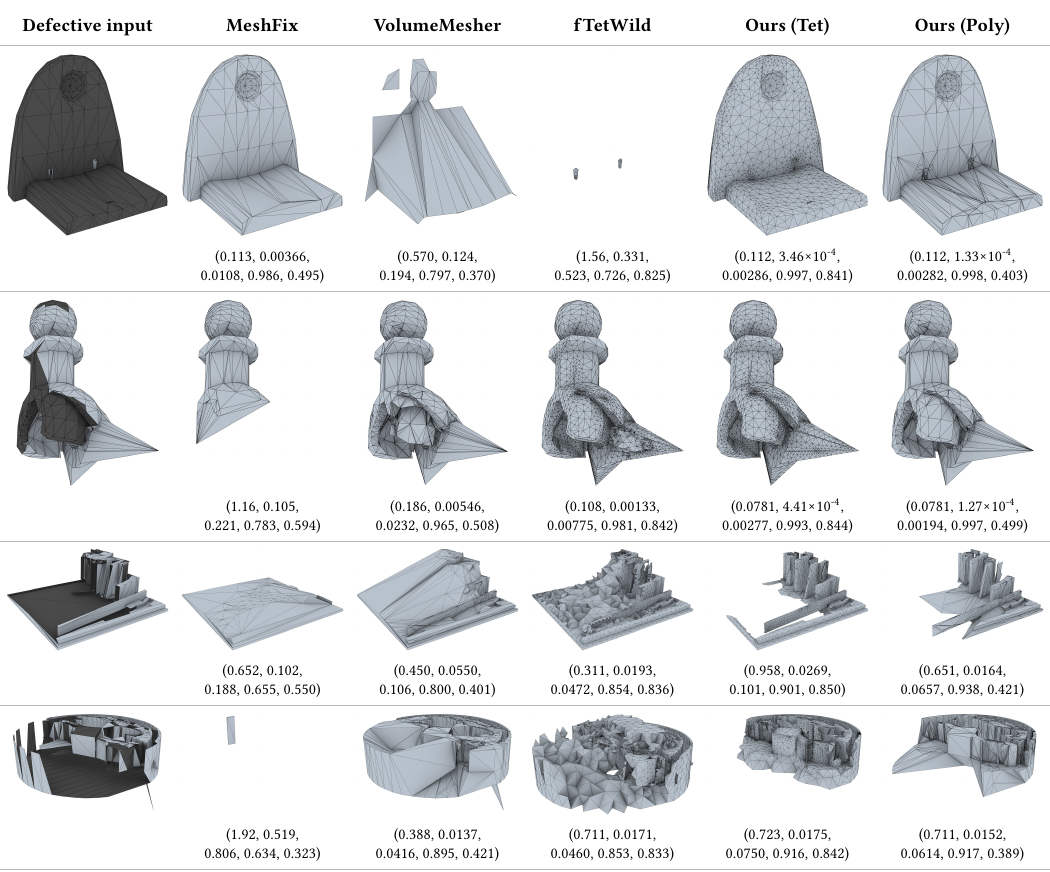}
    \caption{Selected repair results on four defective inputs. From left to right: defective input, MeshFix, VM, fTetWild, Ours (Tet), and Ours (Poly). The upper two rows show favorable cases for our method; the lower two show less favorable cases. Each output is annotated with $(H_s, \operatorname{CD}_1, \operatorname{CD}_2, \operatorname{NC}, \bar q)$: sampled Hausdorff distance, L1 Chamfer distance, L2 Chamfer distance, normal consistency, and mean triangle quality. Black shading indicates back-facing faces.}
    \label{fig:repair_comparison}
\end{figure*}

\paragraph{Repair results.}
Table~\ref{tab:boundary_output} reports cumulative topology counts and mean geometry metrics. Ours (Tet) and Ours (Poly) are the only methods with zero OB, NMV, NME, and SI across all successfully generated outputs. Native fTetWild has no open boundary edges or self-intersection pairs but retains non-manifold vertices and edges. fTetWild also provides a \texttt{--manifold-surface} option that removes non-manifold connectivity by splitting edges and duplicating vertices without changing the surface geometry~\cite{hu2020fast}. The resulting coincident contacts occur exactly at the original non-manifold locations and count as self-intersections under our exact SI criterion. MeshFix retains open boundary edges and intersecting triangle pairs, while VM retains all four types of defects.

Across each method's evaluated successful outputs, Ours (Poly) achieves the lowest mean surface distances and highest mean normal consistency, with Ours (Tet) ranking second in all four metrics. Both configurations outperform the tested baselines on these measures. Compared with VM, which has the lowest mean distances among the baselines, Ours (Poly) reduces mean $\operatorname{CD}_1$, $\operatorname{CD}_2$, and $H_s$ by 72.5\%, 59.8\%, and 31.6\%, respectively. Together with the zero defect counts, these results support the advantage of our method in combining watertight, manifold, self-intersection-free outputs with fidelity to the input.

With the same classifier, Ours (Poly) achieves lower mean surface distances and higher mean normal consistency than Ours (Tet), whereas Ours (Tet) has the second-highest mean triangle quality. The lower triangle quality of Ours (Poly) and VM partly reflects the sliver triangles retained by their input-conforming embeddings. In contrast, fTetWild simplifies and remeshes the input geometry, improving triangle quality while introducing geometric deviations. Fig.~\ref{fig:repair_comparison} shows representative cases of better and worse performance on BPT--ShapeNet inputs. Both configurations largely preserve the observed shape in the first two rows but omit surface regions in the last two.

\paragraph{Runtime.}
The last column of Table~\ref{tab:boundary_output} reports mean repair-process wall-clock time over each method's successful timed outputs. For our method, this includes embedding loading or generation, cell classification, boundary postprocessing, and internal exact validity checks; independent metric evaluation is excluded. Embedding-cache use, thread settings, and internal validation differ across methods and runs, so these means describe the observed process costs rather than a controlled speed benchmark.

\begin{table}[!htbp]
    \caption{Three defective inputs illustrating the relation between input size, embedding size, and runtime. ``Triangles'' gives the input face count; ``Cells'' gives the embedding cell count.}
    \label{tab:runtime_examples}
    \centering
    \small
    \setlength{\tabcolsep}{3pt}
    \begin{tabular*}{\linewidth}{@{\extracolsep{\fill}}lrrrrr@{}}
        \toprule
        & & \multicolumn{2}{c}{Ours (Tet)} & \multicolumn{2}{c}{Ours (Poly)} \\
        \cmidrule(lr){3-4}\cmidrule(lr){5-6}
        Model & Triangles & Cells & Time (s) & Cells & Time (s) \\
        \midrule
        \#1 & 1,197 & 32,558 & 5.786 & 4,166 & 0.647 \\
        \#2 & 1,202 & 170,245 & 28.467 & 25,766 & 2.121 \\
        \#3 & 1,936 & 249,312 & 63.916 & 9,957 & 1.641 \\
        \bottomrule
    \end{tabular*}
\end{table}

Table~\ref{tab:runtime_examples} relates input triangle counts and embedding cell counts to runtime for three models. The first two have almost equal input sizes, but the second produces substantially more cells and takes longer with both embeddings. The third has more input triangles and a larger tetrahedral embedding than either of the others, with a correspondingly longer Tet runtime. Its polyhedral embedding, however, is smaller than that of the second model and takes less time. These cases show that input triangle count alone does not determine computational cost; embedding size also matters.

\begin{figure}[!htbp]
    \centering
    \includegraphics[width=\linewidth]{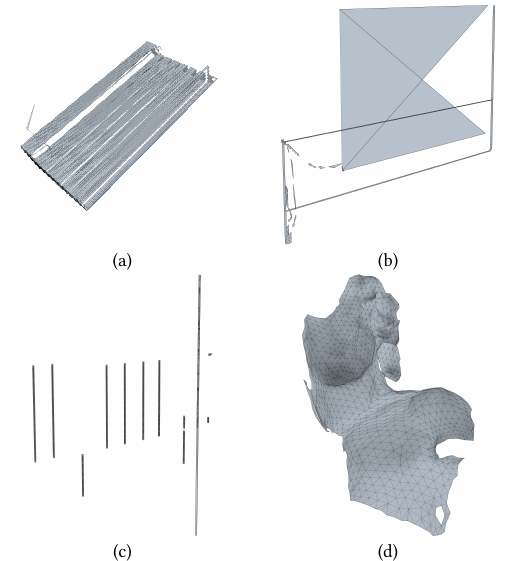}
    \caption{Representative inputs with empty \texttt{IN} cells.}
    \label{fig:gallery}
\end{figure}

\paragraph{Fail cases.}
Among the 2,367 inputs, Ours (Tet), Ours (Poly), fTetWild, and MeshFix fail to produce a repaired mesh on 4, 60, 1, and 165 inputs, respectively, whereas VM returns a mesh for every input. For both configurations of our method, the same four inputs receive no \texttt{IN} labels, leaving no inside--outside interface to extract. Fig.~\ref{fig:gallery} shows the four inputs for which our classifier produces no \texttt{IN} cells. The additional failures of Ours (Poly) mainly occur when VM's exact rational embedding is converted to floating-point coordinates, which can produce degenerate or flipped cells. Our implementation detects such invalid cells and terminates before boundary extraction. Although VM returns a mesh for every input, its outputs on these problematic cases may contain degeneracies that lead to open boundary edges or self-intersections. 

\section{Conclusions}
We present an inside--outside classification method for defective surfaces that does not require consistent face orientations. The key idea is to use short segments between candidate interior and exterior regions to assess whether a labeling agrees with the input geometry. Dual wraps provide these segments, and the Defect Evidence Energy combines their intersection counts and lengths into an area-weighted objective. Iterative graph-cut proposals and group-based refinement reduce this energy to obtain a solid interpretation.

The same classifier operates on tetrahedral and polyhedral embeddings. Experiments show that both configurations maintain classification accuracy under orientation inconsistencies, and that the resulting boundaries support repair of autoregressively generated meshes. The two backends offer different trade-offs between geometric fidelity, triangle quality, and runtime. Future work focuses on reducing the cost of large embeddings and improving the search for low-energy labelings.

\subsection{Limitations and Future Work}
\label{sec:limitations}

\paragraph{Computational scalability.}
The classifier relies on a conforming volumetric embedding, whose resolution and quality affect both the extracted boundary and computational cost. Complex inputs can produce large cell complexes and increase the cost of projection queries, graph cuts, and group-based refinement. Adaptive embeddings and more efficient candidate evaluation may reduce these costs.

\begin{figure}[!htbp]
    \centering
    \includegraphics[width=\linewidth]{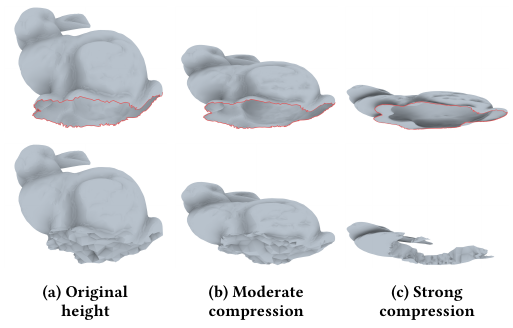}
    \caption{Input with large openings and thin geometry. Top: defective inputs, with open boundaries marked in red. Bottom: boundaries of the computed \texttt{IN} cells. With the proportion of the hole region getting larger, the boundaries follows the inner wall adjacent to the hole rim rather than closing the hole.}
    \label{fig:area_competition}
\end{figure}

\paragraph{Large openings and thin geometry.}
The method assumes that the input contains sufficient evidence for a meaningful solid interpretation. Large openings and thin shapes can make this interpretation ambiguous. Fig.~\ref{fig:area_competition} shows a bunny with a large hole at three heights. At the original and moderately compressed heights, the computed boundary closes near the opening; under strong compression, it follows the inner wall near the hole rim instead. This behavior reflects the area weighting in the Defect Evidence Energy, which can favor a smaller internal interface over closure near the opening. The computed solid therefore depends on both the available geometry and the objective, and need not recover the intended shape.

\paragraph{Nonconvex optimization.}
Nearest opposite-wrap correspondences change with the labels, making the Defect Evidence Energy highly nonconvex. Each accepted update decreases the true energy, and each frozen graph-cut subproblem is solved optimally. However, the variable-depth searches examine restricted neighborhoods, and the stopping tolerance can leave further improvements unexplored. The method therefore returns an approximate local solution without a certificate of local or global optimality. Better proposals and tighter optimality bounds remain open research directions.

\FloatBarrier
{\small
\bibliographystyle{preprint}
\bibliography{DirtyGeomDetect}
}
\appendix
\section{Proof of the Manifold Refinement Guarantee}
\label{app:manifold_refinement}
We prove Theorem~\ref{thm:manifold_refinement} for the tetrahedral refinement rule of Section~\ref{subsec:boundary_extraction}. Write $\mathcal T$, $\Omega$, and $\Gamma$ for the current embedding, the union of its closed \texttt{IN} cells, and the \texttt{IN/OUT} interface. Consider one nonempty vertex operation, with interfaces $\Gamma$ and $\Gamma'$ before and after the operation.

\begin{lemma}\label{lem:nm_cover}
Before relabeling, the following properties hold:
\begin{enumerate}[label=(\alph*)]
  \item Every $t\in\mathcal I_v$ has been subdivided. Every original interior edge,
  interior triangle, and IN tetrahedron containing $v$ has been subdivided and no
  longer survives as its original simplex.
  \item The original interface subcomplex $\Gamma$ is unchanged. Every vertex inserted
  during this operation lies in $\operatorname{Int}\Omega$.
\end{enumerate}
\end{lemma}

\begin{proof}
Interior edges containing $v$ are split directly through $\mathcal E_v$. An interior
triangle containing $v$ is subdivided either through one of its edges in $\mathcal E_v$ or,
if there is no such edge, directly through $\mathcal F_v$. Each $t\in\mathcal I_v$ contains
one of these selected edges or triangles, or else belongs to $\mathcal C_v$. This proves
(a). A selected triangle contains no selected edge, and a selected tetrahedron
contains no selected edge or triangle. Consequently, each selected original
simplex still exists when its turn to be split is reached.

The relative interiors of all selected simplices lie in $\operatorname{Int}\Omega$, and all
incident tetrahedra are IN. These subdivisions preserve the triangulation of the
original interface, proving (b).

\end{proof}

\begin{lemma}
\label{lem:nm_inside}
After relabeling, $v$ has no incident IN tetrahedron. Every old IN interior vertex
$w$ remains an IN interior vertex.
\end{lemma}

\begin{proof}
By Lemma~\ref{lem:nm_cover}(a), all original IN tetrahedra incident to $v$ have been
subdivided. Every remaining IN child containing $v$ is relabeled OUT, so no IN
cell remains incident to $v$.

If an old IN interior vertex $w$ is not adjacent to $v$, no cell containing $w$ is
relabeled. If it is adjacent to $v$, the edge $vw$ is interior and belongs to $\mathcal E_v$.
After this edge is subdivided, no tetrahedron contains both $w$ and $v$. Again, no
cell incident to $w$ is relabeled, and all such cells remain IN.
\end{proof}

\begin{lemma}[Manifoldness of inserted vertices]\label{lem:nm_new}
Every vertex inserted during this operation is a manifold vertex of $\Gamma'$.
\end{lemma}

\begin{proof}
Let $p$ be such a vertex. Before relabeling, $p\in\operatorname{Int}\Omega$, so its link
$\mathcal L=\operatorname{Lk}_{\mathcal T}(p)$ in the refined background mesh is a triangulated two-sphere whose
triangles are all labeled IN. The simplex subdivided to create $p$ contains $v$,
so the subdivision creates the edge $pv$. The candidate sets contain only vertices present at the start of the operation; subsequent subdivisions do not remove this new edge.

In $\mathcal L$, the triangles relabeled OUT are exactly those incident to $v$, whose union
is the closed star $\overline{\operatorname{St}}_{\mathcal L}(v)$. The closed star of a vertex in a
triangulated two-sphere is a disk with circular boundary. Therefore,
\[
\operatorname{Lk}_{\Gamma'}(p)=\partial\overline{\operatorname{St}}_{\mathcal L}(v)\cong S^1.
\]
\end{proof}

\begin{lemma}[Preservation of old manifold vertices]\label{lem:nm_old}
Every old manifold interface vertex $w\ne v$ remains a manifold interface vertex.
\end{lemma}

\begin{proof}
If $w$ is not adjacent to $v$, relabeling does not affect it. If $vw$ is an interior
edge, splitting it removes every tetrahedron containing both $w$ and $v$.
Consequently, no cell incident to $w$ is relabeled, and subdivision alone preserves
its local topology.

It remains to consider $vw\in \Gamma$. Since $w$ is manifold, the IN portion of its
background spherical link,
\[
\mathcal D=\operatorname{Lk}_{\Omega}(w),
\]
is a disk, with $v\in\partial \mathcal D$. Let $a,b$ be the two neighbors of $v$ along
$\partial \mathcal D$.

Every interior edge $vx$ of $\mathcal D$ corresponds to the three-dimensional interior
triangle $wvx$. If the three-dimensional edge $vx$ is interior, it belongs to $\mathcal E_v$.
Otherwise, since $vw$ is also a boundary edge, the triangle $wvx$ contains no edge
in $\mathcal E_v$ and therefore belongs to $\mathcal F_v$. Hence every interior edge of $\mathcal D$ incident
to $v$ is subdivided.

Let $\widetilde{\mathcal D}$ be the refined IN link. Its boundary is unchanged by
Lemma~\ref{lem:nm_cover}(b). The only boundary neighbors of $v$ are still $a,b$;
all its other neighbors lie in $\operatorname{Int}\widetilde{\mathcal D}$. Moreover, the triangle $[v,a,b]$
cannot survive: it would correspond to an unsubdivided original IN tetrahedron
$[w,v,a,b]$, contradicting Lemma~\ref{lem:nm_cover}(a).

Thus $\mathcal H=\overline{\operatorname{St}}_{\widetilde{\mathcal D}}(v)$ is a disk satisfying
\[
\mathcal H\cap\partial\widetilde{\mathcal D}=[a,v]\cup[v,b].
\]
The disk $\mathcal H$ is attached to the boundary of $\widetilde{\mathcal D}$ along a single arc;
the rest of its boundary is a simple arc with interior in $\operatorname{Int}\widetilde{\mathcal D}$.
By the separation property of a properly embedded arc in a PL disk,
\[
\mathcal D'=\overline{\widetilde{\mathcal D}\setminus \mathcal H}\cong D^2.
\]
Relabeling removes exactly the IN link triangles incident to $v$, so $\mathcal D'$ is the
new IN link. Hence $\operatorname{Lk}_{\Gamma'}(w)=\partial \mathcal D'\cong S^1$.
\end{proof}

\begin{proof}[Proof of the topological guarantee]
Let $V_{\mathrm{done}}\subseteq V_{\mathrm{nm}}$ be the set of initial vertices already visited, and let $V_{\mathrm{sing}}(\Gamma)$ denote the current non-manifold interface vertices.
Lemmas~\ref{lem:nm_inside}--\ref{lem:nm_old} yield the invariant
\begin{equation}\label{eq:nm_invariant}
V_{\mathrm{sing}}(\Gamma)\subseteq V_{\mathrm{nm}}\setminus V_{\mathrm{done}}.
\end{equation}
Indeed, old IN interior vertices are not exposed. Old OUT interior vertices stay
in the OUT interior because the IN region only shrinks. Inserted vertices are
manifold, and old manifold interface vertices remain manifold. An operated-on vertex
has no incident IN cell and cannot acquire one later. A skipped vertex either
already has a manifold interface link or has no incident IN cell, and subsequent
operations preserve that property.

Each step involves finitely many subdivisions, and $V_{\mathrm{nm}}$ is finite, so the
algorithm terminates. After the traversal, the right-hand side of
\eqref{eq:nm_invariant} is empty and all interface vertex links are circles.
The interface is therefore a PL two-manifold without boundary. It is compact,
since the mesh is finite, and thus is a closed surface. As a subcomplex of the
geometrically embedded conforming background mesh, it is embedded and has no
self-intersections.
\end{proof}

\end{document}